\pdfoutput=1
\documentclass[11pt]{article}
\usepackage[utf8]{inputenc}
\usepackage[T1]{fontenc}
\usepackage{amsmath,amssymb,amsthm}
\usepackage[margin=1in]{geometry}
\usepackage{hyperref}

\newcommand{\tensor}{\otimes}
\newcommand{\parr}{\bindnasrepma}     
\newcommand{\limp}{\multimap}         
\newcommand{\lneg}[1]{#1^{\bot}}      

\usepackage{stmaryrd}  
\usepackage{proof}
\usepackage{bussproofs}
\usepackage{framed}

\title{Linear Logic via Dependency Relations}
\author{Torben Bra\"uner \and Valeria de Paiva}
\date{}

\begin{document}
\maketitle
\begin{center}
\textit{Dedicated to Luiz Carlos Pereira, with admiration and affection.}
\end{center}

\bigskip

\begin{abstract}
Full Intuitionistic Linear Logic (FILL) is the system with all the
connectives of classical linear logic behaving independently, as they
should intuitionistically. The difficulty is proof-theoretic: a naive
sequent calculus for FILL fails to satisfy cut-elimination, because the
standard term-assignment account over-counts dependencies between formula
occurrences. This note presents a different approach. Instead of decorating
proofs with terms and reading dependency off term syntax, we define a
\emph{dependency relation} directly --- an inductively specified relation
between antecedent and succedent formula occurrences, computed by recursion on the structure of a proof. The FILL condition on implication-right becomes a single constraint on this relation, and cut-elimination goes through by a direct argument; we also show how the argument extends to the exponential modalities ! and ?, outside the scope of the original technical report, via a secondary induction whose details we summarize here. We survey related approaches --- Bierman's diagnosis, Bellin's proof-net repair, Eades and de Paiva's direct syntactic proof, Cockett and Seely's circuit calculus, and Clouston et al.'s deep-inference presentation --- and close with  open questions about the proof theory of FILL.
\end{abstract}

\section{Introduction}

Linear Logic, introduced by Girard in 1987, takes seriously the idea that a hypothesis is a resource: using it once is not the same as using it twice, or not at all. This resource-sensitivity has made Linear Logic useful well beyond proof theory, in areas from concurrency to linguistics to the semantics of functional programming. But Linear Logic also comes with a choice to make, the same choice that ordinary logic makes
between its classical and intuitionistic presentations --- and the choice is less obvious than it looks.

Classical Linear Logic (CLL) is symmetric: sequents have many formulas on both sides, and the multiplicative connectives $\tensor$ and $\parr$ are interderivable with linear implication $\limp$ via negation, exactly as conjunction, disjunction and implication collapse into one another classically once negation is available. Intuitionistic Linear
Logic (ILL), the fragment isolated by Girard and Lafont~\cite{Girard1987:ILL}, restricts every sequent to a
single conclusion. This mirrors the single-conclusion restriction familiar from ordinary intuitionistic logic, and it recovers a clean functional reading of implication: a proof of $A \limp B$ is, constructively, a means of turning a proof of $A$ into a proof of $B$, and nothing else is going on.

The restriction to one conclusion, however, is a blunt instrument. It is not hard to ask for systems that keep multiple conclusions --- the additional expressivity is often wanted -- while still keeping something recognisably intuitionistic about the way implication behaves. This is an old observation in ordinary logic too: multiple-conclusion presentations of intuitionistic propositional logic exist, due to Maehara and others, and they show that intuitionistic implication does not actually require a single conclusion -- it requires that the formula being discharged is genuinely isolated from whatever else the proof concludes. This is, at bottom, a semantic requirement, about what the proof actually depends on rather than about how it happens to be written down; one of our aims below is a syntactic condition that tracks it faithfully.

Full Intuitionistic Linear Logic, FILL, is the linear analogue of this idea. It was introduced by Hyland and de Paiva in 1993~\cite{Hyland1993}, with a more particular motivation behind it than logical curiosity: it was meant as the syntax matching a piece of semantics that already existed. The Dialectica categories, constructed in de Paiva's 1988 Cambridge thesis\cite{DePaiva1988}, arose from Hyland's observation that an internal categorical reading of G\"odel's Dialectica interpretation was possible --- but, unexpectedly, what came out the other end were not models of intuitionistic logic, as one might have guessed from
the interpretation's origins, but models of \emph{linear} logic. FILL was devised as the proof theory that these categorical models call for: a system with all the connectives of classical linear logic, behaving independently of one another as they should intuitionistically.

The question of what makes implication genuinely intuitionistic in a
multiple-conclusion setting had, in fact, been posed independently of linear logic. In joint work with Luiz Carlos Pereira~\cite{DePaivaPereiraFIL}, two
of the ideas underlying the present paper were already present: that
constructivism is not fundamentally about the cardinality of the succedent, but about the behaviour of dependency threads, and that the discharge condition for implication-right should be stated in terms of what the proof actually depends on, not in terms of how many formulas happen to appear. In that setting, the insight remained a structural clarification about intuitionistic logic. Encountering the same difficulty in the linear setting
--- where the analogous naive restriction collapses the system, but a
cardinality-based fix is too blunt --- made clear that an explicit account
of dependency was the right tool in both cases. This note can be read, in
part, as a record of what that tool looks like when taken seriously in the
linear context.

The trouble is that getting this system right, syntactically, turned out to be considerably harder than stating the goal. Schellinx~\cite{Schellinx1991} had already shown that a naive formulation of multiple-conclusion intuitionistic linear logic fails to satisfy cut-elimination --- the central structural property any sequent calculus worth its name ought to have, the property that guarantees proofs can always be normalised, that detours through intermediate lemmas can always be removed. Hyland and de Paiva's 1993 paper attempted to recover cut-elimination by decorating sequents with a term assignment: each formula in a sequent carries a term, and one formula is taken to depend on another exactly when the corresponding variable occurs free in the corresponding term. This is a natural idea --- it is the Curry--Howard correspondence doing what it usually does, making proof-theoretic structure visible at the level of terms.

It does not quite work. The difficulty is in the rule for the multiplicative disjunction $\parr$: stated with term assignment in the most natural way, it forces every formula in the rest of the sequent to depend on the formula being introduced, whether or not there is any genuine connection. These manufactured dependencies are harmless in isolation, but cut-elimination involves pushing cuts upward through the proof, and a cut pushed up through a $\parr$-left inference picks up exactly these spurious dependencies. The result can be a proof that the implication-right rule no longer permits --- a valid FILL derivation transformed, by a perfectly ordinary cut-elimination step, into something that is no longer a FILL derivation at all. At the level of the term assignment, the analogous phenomenon is a well-typed term reducing to
one that no longer types. The lesson is not that FILL itself fails to enjoy
cut-elimination, but that the 1993 syntax was not yet a faithful enough rendering of FILL for the existing cut-elimination argument to apply to it: the term assignment was over-counting dependencies, and so was excluding, or rather silently breaking, derivations that the intended system was supposed to allow.

This note describes a different way of tracking the same idea, one that fixes the problem. Instead of decorating proofs with terms and reading dependency off term syntax, we define a \emph{dependency relation} directly\footnote{The name invites a comparison we want to head off rather than leave implicit. V\"a\"an\"anen's dependence logic~\cite{Vaananen2007} and the independence logic built on it by Gr\"adel and V\"a\"an\"anen~\cite{GradelVaananen2013} use \emph{team semantics} --- sets of assignments to a first-order structure --- to express functional (in)dependence between the \emph{values} that variables take across a team. What we define below is purely proof-theoretic: a relation computed by recursion on a single sequent-calculus derivation, recording which antecedent \emph{formula occurrences} were actually used in deriving a given succedent occurrence. No assignment, team, or semantic value is involved anywhere in it; the resemblance to dependence/independence logic is terminological only.}: an inductively specified relation between occurrences of formulas in the antecedent and the succedent of a sequent, computed by recursion on the structure of a given proof. The definition is built so that ``genuine'' dependencies originate only in axioms, that the introduction of a constant introduces no dependency at all, and that dependencies propagate through each inference exactly as far as they logically should --- no further. With dependency understood this way, the condition characterising FILL becomes a single, simple constraint on the implication-right rule: when a sequent $\Gamma, B \vdash C, \Delta$ is used to derive $\Gamma \vdash B \limp C, \Delta$, none of the formulas remaining in $\Delta$ may depend on $B$. Equivalently: the part of the proof responsible for $B \limp C$ must be a genuinely separate thread from whatever else the proof is doing.

Once dependency is defined this way, cut-elimination goes through by a direct argument: every step of the standard cut-elimination procedure can be shown either to preserve the dependency relation exactly, or to shrink it, and the FILL condition on implication-right is preserved throughout. We give the argument in full, including the exponential modalities $!$ and $?$.
The mistake in the original formulation is corrected along the way. We were not alone in noticing it: Bierman and, independently, Bellin proposed their own corrections at around the same time, by rather different methods, and in the years since, further routes to a cut-elimination result for systems in this family have appeared, including bi-intuitionistic formulations with an explicit co-implication and deep-inference presentations. We discuss these alternatives, and how they relate to the dependency relation given in Section~5.

We think the dependency relation introduced here is worth attention beyond the particular repair job it was built for. It is, in essence, a proof-relevant account of information flow: a record, for any proof, of which hypotheses actually contributed to which conclusions, as opposed to merely being available. This is a natural and reusable notion, and we return to some of its other uses at the end of the note.

This is not, in fact, the first time the same proof-theoretic device has been needed. Twenty years before FILL posed the analogous problem for resource-sensitivity, Anderson and Belnap's natural-deduction systems for the relevance logics $R$, $E$, and $T$~\cite{AndersonBelnap1975} annotated every line of a proof with the set of hypothesis-numbers it genuinely depended on, and restricted conditionalisation --- the introduction rule for implication --- to hypotheses that actually appeared, by this accounting, in the consequent, rather than hypotheses merely in scope. This is the FILL condition under another name, arrived at to solve a different problem: relevance, rather than constructivity in the presence of multiple conclusions. That the same device should recur, independently motivated, twenty years apart and in service of two unrelated logics, is some evidence that it is tracking something real about implication and not merely patching one paper's particular syntax. We do not want to claim more than this. The Anderson--Belnap bookkeeping was never shown to satisfy the harmony that Prawitz, Martin-L\"of, and Dummett ask of a properly matched introduction/elimination pair, and we make no such claim for the relation defined below either; recurrence is evidence that an idea is not ad hoc, not evidence that it is, on its own, theoretically complete. What we take from the comparison is narrower and, we think, on firm ground: tracking genuine dependency to license a discharge is an idea with a track record, in a setting with nothing to do with linearity, and not a device invented once to rescue FILL.

The rest of this note is organised as follows. Section~2 introduces FILL through examples, building the intuition for what dependency ought to mean before any formal definition is given. Section~3 gives the formal system: the dependency relation, its defining clauses for each connective, and the resulting FILL condition. Section~4 carries out the cut-elimination proof. Section~5 concludes, discussing related approaches and some further applications and open questions.

\bigskip

\section{FILL informally: examples first}

Before giving the formal definition of dependency, it is worth building some intuition
for what it needs to capture, and for why getting it right is harder than it first
appears. This section works through four examples: two showing things CLL can prove
that FILL cannot, one showing a theorem FILL \emph{does} prove, and one showing
concretely how the original 1993 term-assignment account went wrong. None of this
requires the formal dependency relation yet --- only the idea, informal for now, that
some conclusions in a proof are produced using a given hypothesis, and others are not.

\subsection{A failure: the multiplicative excluded middle}

In Classical Linear Logic, the sequent $\vdash \lneg{A} \parr A$ is a theorem --- it is
the linear analogue of the classical tautology $\vdash \lnot A \lor A$, and it has a
short, unremarkable proof:

\begin{center}
\begin{prooftree}
\AxiomC{$A \vdash A$}
\RightLabel{\scriptsize $\bot R$}
\UnaryInfC{$A \vdash \bot, A$}
\RightLabel{\scriptsize $\limp R$}
\UnaryInfC{$\vdash A \limp \bot, A$}
\RightLabel{\scriptsize $\parr R$}
\UnaryInfC{$\vdash (A \limp \bot) \parr A$}
\end{prooftree}
\end{center}

\noindent (recall that linear negation $\lneg{A}$ is defined as $A \limp \bot$, so the end-sequent
reads $\vdash \lneg{A} \parr A$). This proof is not valid in FILL. Look at the implication-right step in the middle: it derives $\vdash A \limp \bot, A$ from $A \vdash \bot, A$ by discharging the hypothesis $A$. But the formula remaining in the succedent --- also, confusingly, called $A$ --- is exactly the formula that was just used as the axiom on the left. It was \emph{produced using} the hypothesis being discharged. Intuitively, the proof of $A \vdash \bot, A$ used its only hypothesis, $A$,
to derive the right-hand $A$ directly (by the axiom rule); there is no sense in which the rest of the succedent was derived independently of $A$. So this is precisely the situation the FILL condition is designed to rule out.

It is not hard to check, and worth doing once to get a feel for the system, that \emph{every} proof of $A \vdash \bot, A$ has this same character --- the only way to derive this sequent at all is essentially the axiom step above --- so the sequent $\vdash \lneg{A} \parr A$ has no FILL-valid proof. This already shows that FILL is a
genuinely more restrictive system than CLL, not merely a relabelling of it.

\subsection{A success: a real FILL theorem}

It would be easy to come away from the previous example thinking FILL is too weak to prove anything interesting beyond what intuitionistic linear logic already proves with a single conclusion. That is not the case, although the example we use to make the point is, in a sense, the opposite of the previous one: every sequent in the derivation below,
including the end-sequent, has exactly one formula in its succedent, so the FILL condition never has a chance to bite. The theorem is one that intuitionistic linear logic already proves on its own; what is worth noticing is that FILL proves it too, using its own primitive linear implication rather than borrowing any classical shortcut.

\begin{center}
\begin{prooftree}
\AxiomC{$A \vdash A$}
\AxiomC{$B \vdash B$}
\RightLabel{\scriptsize $\limp L$}
\BinaryInfC{$A \limp B, A \vdash B$}
\AxiomC{$\bot \vdash \bot$}
\RightLabel{\scriptsize $\limp L$}
\BinaryInfC{$A \limp B, A, B \limp \bot \vdash \bot$}
\RightLabel{\scriptsize $\tensor L$}
\UnaryInfC{$A \limp B, A \tensor (B \limp \bot) \vdash \bot$}
\RightLabel{\scriptsize $\limp R$}
\UnaryInfC{$A \limp B \vdash (A \tensor (B \limp \bot)) \limp \bot$}
\end{prooftree}
\end{center}

\noindent reading the end-sequent as $A \limp B \vdash \lneg{(A \tensor \lneg{B})}$, using the abbreviation for linear negation again: if $A$ implies $B$, then it is not the case that $A$ holds together with not-$B$. Classically this would be immediate, almost not worth
proving, since classical linear implication is \emph{defined} as
$A \limp B := \lneg{A} \parr B$, making $A \limp B$ and $\lneg{(A \tensor \lneg{B})}$ the same formula by de Morgan duality, up to the usual double-negation identification. FILL does not have that shortcut available: $\limp$ is a connective in its own right, entirely
independent of $\tensor$, $\parr$, and linear negation, exactly because one of the things that makes FILL more intuitionistic than CLL is that its connectives are not interderivable. So this derivation is not bookkeeping; it is a genuine proof, built from the actual rules for $\limp$ and $\tensor$, of a fact that in CLL would follow from
a definition. The example is worth keeping in mind for Section~3: it shows that the FILL condition is not in tension with ordinary single-conclusion reasoning, and that FILL is not merely a weaker shadow of CLL but a system that earns its theorems independently. The condition only bites when there genuinely are multiple conclusions sitting next to a formula being discharged, which is exactly the situation in
Section~2.1, and not the situation here.

\subsection{What went wrong in 1993, made concrete}
 
The 1993 formulation of FILL used a term assignment: every formula in a sequent carries
a term, written $x:A$ for a hypothesis and $t:B$ for a conclusion, and a conclusion was
taken to depend on a hypothesis exactly when the corresponding variable occurred free in
the corresponding term. This is a reasonable design, and it works correctly for most of
the rules of the system. The rule that causes trouble is the left rule for the
multiplicative disjunction $\parr$, and it is worth seeing the trouble in a fully
concrete case before looking at it in general.
 
Suppose a proof establishes $\vdash A, P$: that is, from no hypotheses at all, it
concludes either $A$ or some entirely unrelated fact $P$ --- unrelated in the strong
sense that the part of the proof responsible for $P$ never mentions $A$ at all. Suppose
separately that $A$ and $B$ together let us conclude $Q$, written $A, B \vdash Q$. We can
combine these two facts by cutting on $A$: from $\vdash A, P$ and $A, B \vdash Q$, cut
gives us $B \vdash P, Q$. This is entirely unremarkable: either we get $Q$ (if the first
proof's $A$-branch was used) or we still have $P$ sitting there untouched (if it
wasn't), and either way $B$ alone, together with the cut, accounts for the whole thing.
In particular $P$, which never had anything to do with $A$ or $B$, should certainly not
be regarded as depending on $B$.
 
Now bring in a third, separate fact: suppose $C \vdash R$ holds on its own, for some
other unrelated conclusion $R$. The formula $C$ here is a fresh hypothesis, unconnected
to $A$, $B$, $P$, or $Q$. The $\parr$-left rule lets us combine the hypothesis $B$ from
one proof with the hypothesis $C$ from another into a single hypothesis $B \parr C$.
There are two orders in which we can build a single proof using all three facts
$\vdash A, P$, $A, B \vdash Q$, and $C \vdash R$, and both reach the very same
end-sequent, $B \parr C \vdash P, Q, R$.
 
The first order performs the cut on $A$ first, exactly as in the paragraph above, and
only afterward brings in $C \vdash R$ via $\parr$-left:
 
\begin{center}
\begin{prooftree}
\AxiomC{$\vdash A, P$}
\AxiomC{$A, B \vdash Q$}
\RightLabel{\scriptsize $Cut$}
\BinaryInfC{$B \vdash P, Q$}
\AxiomC{$C \vdash R$}
\RightLabel{\scriptsize $\parr L$}
\BinaryInfC{$B \parr C \vdash P, Q, R$}
\end{prooftree}
\end{center}
 
The second order performs the $\parr$-left step first, combining $A, B \vdash Q$ with
$C \vdash R$ before $A$ is ever cut away, and only afterward cuts against $\vdash A, P$:
 
\begin{center}
\begin{prooftree}
\AxiomC{$A, B \vdash Q$}
\AxiomC{$C \vdash R$}
\RightLabel{\scriptsize $\parr L$}
\BinaryInfC{$A, B \parr C \vdash Q, R$}
\AxiomC{$\vdash A, P$}
\RightLabel{\scriptsize $Cut$}
\BinaryInfC{$B \parr C \vdash P, Q, R$}
\end{prooftree}
\end{center}
 
Both trees end in the same sequent, $B \parr C \vdash P, Q, R$, and they had better
agree on what depends on what, since cut-elimination is precisely the process of
rewriting a proof built in one order into a proof built in the other, and it must not
change whether the proof counts as intuitionistic. But under the 1993 term-assignment
account, the $\parr$-left rule makes \emph{every} formula in the succedent depend on the
newly formed disjunction --- here, $B \parr C$ --- regardless of whether that formula
had anything to do with the hypotheses being combined. Look at where $P$ sits in each
tree. In the first tree, $P$ passes through the $Cut$ step untouched, surviving from the
left-hand premise exactly as it was, and the $\parr$-left step happens afterward with
$P$ playing no role in it at all; nothing in this tree ever declares $P$ dependent on
anything. In the second tree, the $\parr$-left step fires \emph{before} $P$ even enters
the picture, tagging $Q$ and $R$ as dependent on $B \parr C$; then the final $Cut$ step
merges $P$ into the same succedent as $Q$ and $R$, and through the cut on $A$, $B \parr
C$ inherits a connection to $A$. Tracing this through the 1993 account shows $P$ ends up
tagged as dependent on $A$ in the second tree, even though $P$, by construction, never
had anything to do with $A$ at all.
 
The two orders disagree, and that disagreement is the whole problem. If a lower part of
the proof had discharged $A$ via implication-right while $P$ was sitting in the
succedent --- relying on the fact that $P$ does not depend on $A$, as is correctly the
case in the first order --- that implication-right step was valid in a proof built in
the first order, but becomes invalid once cut-elimination rewrites it into the second
order. A FILL-valid proof, transformed by an unremarkable cut-elimination step, becomes
a derivation the FILL condition no longer permits. At the level of terms, the same thing
shows up as a well-typed term reducing, under an entirely standard reduction rule, to a
term that no longer type-checks.
 
The same phenomenon happens with arbitrary surrounding contexts, not just the bare
hypotheses and single bystander formula $P$ used above to make it vivid. Writing
$\Gamma_1, \Gamma_2, \Gamma_3$ for whatever else might sit in the three antecedents, and
$\Delta_1, \Delta_2, \Delta_3$ for whatever else might sit in the three succedents
alongside $A$, $Q$, and $R$ respectively, the second order above is the general picture
 
\begin{center}
\begin{prooftree}
\AxiomC{$\Gamma_1 \vdash A, \Delta_1$}
\AxiomC{$\Gamma_2, A, B \vdash \Delta_2$}
\AxiomC{$\Gamma_3, C \vdash \Delta_3$}
\RightLabel{\scriptsize $\parr L$}
\BinaryInfC{$\Gamma_2, \Gamma_3, A, B \parr C \vdash \Delta_2, \Delta_3$}
\RightLabel{\scriptsize $Cut$}
\BinaryInfC{$\Gamma_1, \Gamma_2, \Gamma_3, B \parr C \vdash \Delta_1, \Delta_2, \Delta_3$}
\end{prooftree}
\end{center}
 
\noindent and the first order is
 
\begin{center}
\begin{prooftree}
\AxiomC{$\Gamma_1 \vdash A, \Delta_1$}
\AxiomC{$\Gamma_2, A, B \vdash \Delta_2$}
\RightLabel{\scriptsize $Cut$}
\BinaryInfC{$\Gamma_1, \Gamma_2, B \vdash \Delta_1, \Delta_2$}
\AxiomC{$\Gamma_3, C \vdash \Delta_3$}
\RightLabel{\scriptsize $\parr L$}
\BinaryInfC{$\Gamma_1, \Gamma_2, \Gamma_3, B \parr C \vdash \Delta_1, \Delta_2, \Delta_3$}
\end{prooftree}
\end{center}
 
\noindent reaching the same end-sequent $\Gamma_1, \Gamma_2, \Gamma_3, B \parr C \vdash
\Delta_1, \Delta_2, \Delta_3$ by two different routes, which disagree about the
dependencies on $A$ of formulas in $\Delta_1$, for exactly the reason just illustrated
with $P$.
 
This is the crux of the difficulty, and it is worth dwelling on, because the fix in
Section~3 is best understood as a direct response to it. The problem is not that
dependency is the wrong idea --- it is that the 1993 account of dependency, via the
$\parr$-left rule specifically, attributes a dependency that genuinely is not there. A
formula in $\Delta_2$ that has nothing to do with $A$ should not depend on $A$ merely
because it happens to sit in a sequent alongside a formula, $B \parr C$, that does. The
dependency relation defined in Section~3 is built precisely so that this rule does not
over-generate: it will track exactly the dependencies that the multiplicative
disjunction's own logical content warrants, and no more.

\subsection{A second failure, more structurally revealing}

The example in Section~2.1 already shows that FILL is a genuinely more restrictive
system than CLL. But it is a small example, and it is worth seeing a second one where
the failure has more moving parts, because it shows the dependency mechanism doing real
work rather than simply ruling out one degenerate case.

Consider the sequent
\[
  (A \tensor B) \limp (C \parr D) \;\vdash\; (A \limp C) \parr (B \limp D).
\]
This is provable in CLL:

\begin{center}
\begin{prooftree}
\AxiomC{$A \vdash A$}
\AxiomC{$B \vdash B$}
\RightLabel{\scriptsize $\tensor R$}
\BinaryInfC{$A, B \vdash A \tensor B$}
\AxiomC{$C \vdash C$}
\AxiomC{$D \vdash D$}
\RightLabel{\scriptsize $\parr L$}
\BinaryInfC{$C \parr D \vdash C, D$}
\RightLabel{\scriptsize $\limp L$}
\BinaryInfC{$(A \tensor B) \limp (C \parr D), A, B \vdash C, D$}
\RightLabel{\scriptsize $\limp R$}
\UnaryInfC{$(A \tensor B) \limp (C \parr D), A \vdash C, B \limp D$}
\RightLabel{\scriptsize $\limp R$}
\UnaryInfC{$(A \tensor B) \limp (C \parr D) \vdash A \limp C, B \limp D$}
\RightLabel{\scriptsize $\parr R$}
\UnaryInfC{$(A \tensor B) \limp (C \parr D) \vdash (A \limp C) \parr (B \limp D)$}
\end{prooftree}
\end{center}

Neither implication-right step in this proof is FILL-valid, and it is worth tracing
through why, since the two failures are of slightly different characters.

At the first implication-right step, we discharge $B$ from
$(A \tensor B) \limp (C \parr D), A, B \vdash C, D$ to get
$(A \tensor B) \limp (C \parr D), A \vdash C, B \limp D$. The succedent left behind is
$\{C\}$. Does $C$ depend on $B$? Trace it back informally, the same way we did in
Section~2.1: $C$ and $D$ both came from the axiom-derived sequent $C \parr D \vdash C, D$,
where neither depends on anything (the axioms $C \vdash C$ and $D \vdash D$ are entirely
separate proofs). But $C$ and $D$ were then produced jointly, in a single step, by using
the antecedent formula $(A \tensor B) \limp (C \parr D)$ together with a proof of
$A \tensor B$ --- and that proof of $A \tensor B$ genuinely needed \emph{both} $A$ and
$B$ together (it was built by combining the separate axioms $A \vdash A$ and
$B \vdash B$). There is no way to single out which part of ``$C, D$'' came from $A$ and
which came from $B$: the single hypothesis $A \tensor B$ was used as a whole to produce
both conclusions at once. So both $C$ and $D$ should count as depending on both $A$ and
$B$, by the same reasoning that made the axiom step in Section~2.1 a genuine dependency:
whatever proof was actually used to derive a formula is what that formula depends on,
and here one proof --- of $A \tensor B$ --- was used to license both $C$ and $D$
together. So when we try to discharge $B$ and leave $C$ behind, $C$ does depend on $B$,
and the FILL condition fails outright.

At the second implication-right step, we discharge $A$ from
$(A \tensor B) \limp (C \parr D), A \vdash C, B \limp D$ to get
$(A \tensor B) \limp (C \parr D) \vdash A \limp C, B \limp D$. By exactly the same
reasoning, $B \limp D$ --- which inherits $D$'s dependencies, since $D$ was left
untouched by the first implication-right step --- depends on $A$. So this step fails the
FILL condition too.

Both failures trace back to the same source: the implication-left rule for
$(A \tensor B) \limp (C \parr D)$ does not, and should not, distinguish which part of
$C \parr D$ came from which part of $A \tensor B$. The proof genuinely uses \emph{both}
$A$ and $B$ together to justify \emph{both} $C$ and $D$ together; there is no way to
cleanly separate ``the part of the proof about $A$ and $C$'' from ``the part about $B$
and $D$''. This is exactly why the sequent fails in FILL: the two conclusions
$A \limp C$ and $B \limp D$, sitting side by side under $\parr$, would need to have been
established by independent threads of reasoning, and they were not.

This sequent is, in fact, the linear-logic counterpart of a familiar failure in ordinary
intuitionistic logic: the sequent $A \Rightarrow (C \lor D) \vdash (A \Rightarrow C) \lor
(A \Rightarrow D)$ is a classical theorem but is not intuitionistically valid, for
essentially the same reason --- knowing that $A$ implies $C$-or-$D$ does not tell you,
constructively, \emph{which} of $C$ or $D$ you will get, and so does not let you separate
out an implication to $C$ from an implication to $D$. The resemblance is not an
accident: $\parr$ behaves enough like $\lor$ that the same distributivity failure shows
up in both settings, and it is a useful touchstone for the dependency relation's job
throughout the rest of this note --- wherever a single hypothesis is shared across what
looks like it should be two separate conclusions, expect the FILL condition to bite.

\section{The formal system}

We now make precise the intuitions built up in Section~2. We first fix Classical
Linear Logic as the ambient system, then define the dependency relation that singles
out FILL as a subsystem of it. As we will see, the definition of a FILL proof is
disarmingly simple to state once dependency is in hand: \emph{a FILL proof is just a
CLL proof in which every application of the implication-right rule happens to satisfy
a side-condition on dependency.} FILL has no rules of its own; it is CLL together with
a discipline about which CLL proofs count.

\subsection{Formulae and rules}

\textbf{Definition 3.1.} Formulae of Classical Linear Logic (CLL) are given by the
grammar
\[
  A ::= A \tensor A \mid I \mid A \parr A \mid \bot \mid A \limp A \mid {!}A \mid {?}A
\]
The metavariables $A, B, C$ range over formulae built this way, and $\Gamma, \Delta$ range over lists
of formulae.

We write two-sided sequents $\Gamma \vdash \Delta$ throughout, rather than the
one-sided presentation common elsewhere, because the finer distinctions we need ---
between the antecedent and the succedent of a sequent --- are exactly what the
two-sided style is designed to make visible.

\textbf{Definition 3.2.} The inference rules for CLL are the standard ones; we record
them in full in Appendix A. We pay no special attention to the structural rules of exchange and take them for granted throughout.
The metavariables $\pi, \tau$ range over derivations as well as completed proofs.

\subsection{Formula occurrences and the dependency relation}

To state the FILL condition we need to talk about \emph{occurrences} of formulae
within a specific proof, not just formulae in the abstract: a sequent's antecedent or
succedent may, after all, contain two occurrences of the same formula, and we need to
be able to tell them apart. From here on, by a small abuse of notation, we let
$A, B, C$ range over occurrences of formulae as well as over formulae themselves, and
similarly let $\Gamma, \Delta$ range over sets of occurrences as well as over lists of
formulae; which reading is meant should always be clear from context. We use primes,
$A'$ and $A''$, when we need to distinguish two occurrences of the same formula
explicitly. For instance, the two occurrences of $P$ in the antecedent of
$P, P \vdash P \tensor P$ are one and the same formula but distinct occurrences of it,
written $P'$ and $P''$ when we need to tell them apart.

The central question we want to answer, given a proof $\tau$ of a sequent
$\Gamma \vdash \Delta$, is this: for a given occurrence $A$ in the succedent $\Delta$,
which occurrences in the antecedent $\Gamma$ did the proof actually use in deriving
$A$? We write this set $\mathrm{Dep}_\tau(A)$ --- the \emph{dependencies} of $A$ in
$\tau$ --- and define it by recursion on the structure of $\tau$.

One small piece of bookkeeping is needed first. As a proof is built up rule by rule, a
formula occurrence's dependency set sometimes needs to be \emph{updated}: when an
inference combines several formulae into one (for instance, $\tensor$-left combines
$B$ and $C$ into $B \tensor C$), any occurrence that depended on $B$ or $C$ now depends
on the combined formula instead. We make this precise with a substitution-style
operation on sets of occurrences.

\textbf{Definition 3.3.} Let $\Gamma, \Delta, \Delta'$ be sets of formula occurrences.
We write $\Gamma[\Delta \mapsto \Delta']$ for the set of occurrences
\[
  \Gamma[\Delta \mapsto \Delta'] =
  \begin{cases}
    (\Gamma - \Delta) \cup \Delta' & \text{if } \Gamma \cap \Delta \neq \emptyset \\
    \Gamma & \text{otherwise.}
  \end{cases}
\]
In words: if $\Gamma$ contains any of the occurrences being replaced, swap them all
out for the new occurrences in $\Delta'$; if it contains none of them, leave $\Gamma$
untouched. The ``all or nothing'' character of this operation matters: the rules below
only ever invoke it in situations where $\Gamma$ either contains every occurrence in
$\Delta$ or contains none of them, so the ambiguous in-between case never actually
arises.

\noindent\textit{A worked example.} Suppose $\Gamma = \{P, Q\}$. Computing
$\Gamma[\{Q\} \mapsto \{Q \tensor R\}]$ falls into the first case, since
$Q \in \Gamma$: every occurrence of $Q$ is exchanged for $Q \tensor R$, giving
$\{P, Q \tensor R\}$. By contrast, $\Gamma[\{S\} \mapsto \{T\}]$ falls into the second
case, since $S \notin \Gamma$ to begin with: the operation does nothing, and the result
is simply $\{P, Q\}$ again.

We can now state the inductive definition of $\mathrm{Dep}_\tau$. Two principles guide
every clause: genuine dependencies originate only at axioms --- an axiom $A \vdash A$
is the one place a succedent occurrence is stipulated, by fiat, to depend on an
antecedent occurrence --- and introducing a constant (the units $I$ or the falsum
$\bot$) never creates a dependency, since constants carry no information to depend on.
Every other clause is some combination of ``inherit the dependency set of the
immediate subproof or subproofs unchanged'' and ``update a dependency set using
Definition~3.3 to reflect formulae that were just combined or discharged.''

\textbf{Definition 3.4.} Let $\tau$ be a proof in CLL with end-sequent
$\Gamma \vdash \Delta$, and let $A$ be a formula occurrence in $\Delta$. Writing
$\tau_1$ (and $\tau_2$, where the rule has two premisses) for the immediate
subproof(s) of $\tau$, we define $\mathrm{Dep}_\tau(A)$ by induction on $\tau$,
according to the following cases. (We display the multiplicative connectives and
structural rules here; the rules for the exponential modalities $!$, $?$, and their
associated structural rules, follow exactly the same pattern and are given in full in
Appendix~A, Figure~2.)

\begin{framed}
\bigskip
\noindent\textbf{Axiom.}
\begin{center}
\begin{prooftree}
\AxiomC{}
\RightLabel{\scriptsize $Ax$}
\UnaryInfC{$A' \vdash A''$}
\end{prooftree}
\end{center}
$\mathrm{Dep}_\tau(A'') = \{A'\}$

\bigskip
\noindent\textbf{Cut.}
\begin{center}
\begin{prooftree}
\AxiomC{$\Gamma \vdash B, \Delta$}
\AxiomC{$\Gamma_2, B \vdash \Delta_2$}
\RightLabel{\scriptsize $Cut$}
\BinaryInfC{$\Gamma_2, \Gamma \vdash \Delta_2, \Delta$}
\end{prooftree}
\end{center}
If $A \in \Delta$: $\mathrm{Dep}_\tau(A) = \mathrm{Dep}_{\tau_1}(A)$.
If $A \in \Delta_2$: $\mathrm{Dep}_\tau(A) = \mathrm{Dep}_{\tau_2}(A)[\{B\} \mapsto
\mathrm{Dep}_{\tau_1}(B)]$.

\bigskip
\noindent\textbf{$\tensor$-left.}
\begin{center}
\begin{prooftree}
\AxiomC{$\Gamma, B, C \vdash \Delta$}
\RightLabel{\scriptsize $\tensor L$}
\UnaryInfC{$\Gamma, B \tensor C \vdash \Delta$}
\end{prooftree}
\end{center}
$\mathrm{Dep}_\tau(A) = \mathrm{Dep}_{\tau_1}(A)[\{B, C\} \mapsto \{B \tensor C\}]$.

\bigskip
\noindent\textbf{$\tensor$-right.}
\begin{center}
\begin{prooftree}
\AxiomC{$\Gamma \vdash B, \Delta$}
\AxiomC{$\Gamma_2 \vdash C, \Delta_2$}
\RightLabel{\scriptsize $\tensor R$}
\BinaryInfC{$\Gamma, \Gamma_2 \vdash B \tensor C, \Delta, \Delta_2$}
\end{prooftree}
\end{center}
If $A \in \Delta$: $\mathrm{Dep}_\tau(A) = \mathrm{Dep}_{\tau_1}(A)$.
If $A \in \Delta_2$: $\mathrm{Dep}_\tau(A) = \mathrm{Dep}_{\tau_2}(A)$.
If $A = B \tensor C$: $\mathrm{Dep}_\tau(A) = \mathrm{Dep}_{\tau_1}(B) \cup
\mathrm{Dep}_{\tau_2}(C)$.

\bigskip
\noindent\textbf{$I$-left.}
\begin{center}
\begin{prooftree}
\AxiomC{$\Gamma \vdash \Delta$}
\RightLabel{\scriptsize $IL$}
\UnaryInfC{$\Gamma, I \vdash \Delta$}
\end{prooftree}
\end{center}
$\mathrm{Dep}_\tau(A) = \mathrm{Dep}_{\tau_1}(A)$.

\bigskip
\noindent\textbf{$I$-right.}
\begin{center}
\begin{prooftree}
\AxiomC{}
\RightLabel{\scriptsize $IR$}
\UnaryInfC{$\vdash I$}
\end{prooftree}
\end{center}
$\mathrm{Dep}_\tau(I) = \emptyset$.

\bigskip
\noindent\textbf{$\parr$-left.}
\begin{center}
\begin{prooftree}
\AxiomC{$\Gamma, B \vdash \Delta$}
\AxiomC{$\Gamma_2, C \vdash \Delta_2$}
\RightLabel{\scriptsize $\parr L$}
\BinaryInfC{$\Gamma, \Gamma_2, B \parr C \vdash \Delta, \Delta_2$}
\end{prooftree}
\end{center}
If $A \in \Delta$: $\mathrm{Dep}_\tau(A) = \mathrm{Dep}_{\tau_1}(A)[\{B\} \mapsto
\{B \parr C\}]$.
If $A \in \Delta_2$: $\mathrm{Dep}_\tau(A) = \mathrm{Dep}_{\tau_2}(A)[\{C\} \mapsto
\{B \parr C\}]$.

\bigskip
\noindent\textbf{$\parr$-right.}
\begin{center}
\begin{prooftree}
\AxiomC{$\Gamma \vdash B, C, \Delta$}
\RightLabel{\scriptsize $\parr R$}
\UnaryInfC{$\Gamma \vdash B \parr C, \Delta$}
\end{prooftree}
\end{center}
If $A \in \Delta$: $\mathrm{Dep}_\tau(A) = \mathrm{Dep}_{\tau_1}(A)$.
If $A = B \parr C$: $\mathrm{Dep}_\tau(A) = \mathrm{Dep}_{\tau_1}(B) \cup
\mathrm{Dep}_{\tau_1}(C)$.

\bigskip
\noindent\textbf{$\bot$-left.} $\bot \vdash{}$ (nothing to define: $\bot$-left has no
succedent occurrence).

\bigskip
\noindent\textbf{$\bot$-right.}
\begin{center}
\begin{prooftree}
\AxiomC{$\Gamma \vdash \Delta$}
\RightLabel{\scriptsize $\bot R$}
\UnaryInfC{$\Gamma \vdash \bot, \Delta$}
\end{prooftree}
\end{center}
If $A \in \Delta$: $\mathrm{Dep}_\tau(A) = \mathrm{Dep}_{\tau_1}(A)$.
If $A = \bot$: $\mathrm{Dep}_\tau(A) = \emptyset$.

\bigskip
\noindent\textbf{$\limp$-left.}
\begin{center}
\begin{prooftree}
\AxiomC{$\Gamma \vdash B, \Delta$}
\AxiomC{$\Gamma_2, C \vdash \Delta_2$}
\RightLabel{\scriptsize $\limp L$}
\BinaryInfC{$\Gamma, \Gamma_2, B \limp C \vdash \Delta, \Delta_2$}
\end{prooftree}
\end{center}
If $A \in \Delta$: $\mathrm{Dep}_\tau(A) = \mathrm{Dep}_{\tau_1}(A)$.
If $A \in \Delta_2$: $\mathrm{Dep}_\tau(A) = \mathrm{Dep}_{\tau_2}(A)[\{C\} \mapsto
\{B \limp C\} \cup \mathrm{Dep}_{\tau_1}(B)]$.

\bigskip
\noindent\textbf{$\limp$-right.}
\begin{center}
\begin{prooftree}
\AxiomC{$\Gamma, B \vdash C, \Delta$}
\RightLabel{\scriptsize $\limp R$}
\UnaryInfC{$\Gamma \vdash B \limp C, \Delta$}
\end{prooftree}
\end{center}
If $A \in \Delta$: $\mathrm{Dep}_\tau(A) = \mathrm{Dep}_{\tau_1}(A)[\{B\} \mapsto
\emptyset]$.
If $A = B \limp C$: $\mathrm{Dep}_\tau(A) = \mathrm{Dep}_{\tau_1}(C)[\{B\} \mapsto
\emptyset]$.
\end{framed}

\bigskip
If $\tau$ ends in $\Gamma \vdash \Delta$, and $B, A$ are occurrences in $\Gamma, \Delta$
respectively, we say \emph{$A$ depends on $B$ in $\tau$} exactly when
$B \in \mathrm{Dep}_\tau(A)$. Given two proofs $\tau, \tau'$ of the same end-sequent, we
say $\tau$ has \emph{the same dependencies as} $\tau'$ when, for every $C$ in the
antecedent and every $A$ in the succedent, $A$ depends on $C$ in $\tau$ if and only if
$A$ depends on $C$ in $\tau'$; and $\tau$ has \emph{fewer dependencies than} $\tau'$
when $A$ depends on $C$ in $\tau$ always entails $A$ depends on $C$ in $\tau'$ (but not
necessarily conversely).

\bigskip
\noindent\textit{Remark on presentation.} An equivalent way to package this same
information is as a single relation
$\mathrm{Dep}(\tau) \subseteq \Gamma \times \Delta$, with $(B, A) \in \mathrm{Dep}(\tau)$
read as ``$A$ depends on $B$.'' This is exactly the graph of the function
$A \mapsto \mathrm{Dep}_\tau(A)$ defined above; the two formulations carry identical
mathematical content; only the emphasis differs.

\subsection{Reading the table: two examples worth pausing on}

A reader meeting this table for the first time should pause on two cases, since they
carry most of the conceptual weight: the Cut rule and the $\limp$-left rule, both of
which involve a formula occurrence ($B$ in each case) that is consumed by the
inference, with its dependencies needing to be passed on to whatever inherits its
role.

Take the Cut rule. We are cutting a proof of $\Gamma \vdash B, \Delta$ against a proof
of $\Gamma_2, B \vdash \Delta_2$, producing $\Gamma_2, \Gamma \vdash \Delta_2, \Delta$. A
succedent occurrence $A$ surviving on the $\Delta$ side is untouched by the cut --- it
never had anything to do with the formula $B$ being cut, so its dependencies are
exactly what they were in $\tau_1$. A succedent occurrence $A$ on the $\Delta_2$ side is
more interesting: in $\tau_2$, $A$ might have depended on the antecedent occurrence
$B$. After the cut, that $B$ is gone --- but the dependency has not vanished, it has
merely been routed through: $A$ now depends on whatever $B$ itself depended on in
$\tau_1$, in addition to whatever else $A$ already depended on. This is exactly what
the substitution $\mathrm{Dep}_{\tau_2}(A)[\{B\} \mapsto \mathrm{Dep}_{\tau_1}(B)]$
computes: replace the dependency on $B$, if there was one, with the set of things $B$
depended on. If $A$ did not depend on $B$ in $\tau_2$ to begin with, the substitution
does nothing (recall the ``all or nothing'' character of Definition~3.3) and $A$'s
dependencies are simply $\mathrm{Dep}_{\tau_2}(A)$, unchanged.

The $\limp$-left rule has the same flavour, and is worth comparing directly to Cut: it
is, after all, essentially built from an implicit cut against the hypothesis $B$ used
to discharge $B \limp C$. The same substitution appears,
$\mathrm{Dep}_{\tau_2}(A)[\{C\} \mapsto \{B \limp C\} \cup \mathrm{Dep}_{\tau_1}(B)]$,
with one difference --- the occurrence being replaced is $C$, not $B$, since it is $C$
(not $B$) that sits in the position later inherited by the new formula $B \limp C$.
Once again: if $A$ depended on $C$ in $\tau_2$, that dependency is replaced by a
dependency on the newly formed implication $B \limp C$ itself, together with
everything that the proof of $B$ required.

\noindent\textit{A worked example.} Abstract metavariables make the mechanics of the
table easy to state and easy to lose track of; it helps to watch a concrete instance
run all the way through. Take the tiny proof
\begin{center}
\begin{prooftree}
\AxiomC{$P' \vdash P''$}
\AxiomC{$Q' \vdash Q''$}
\RightLabel{\scriptsize $\limp L$}
\BinaryInfC{$P', P'' \limp Q' \vdash Q''$}
\end{prooftree}
\end{center}
of $P, P \limp Q \vdash Q$ --- two axioms combined by a single $\limp$-left step, with
primes attached so the two occurrences of $P$ and the two of $Q$ stay
distinguishable. Here $P''$ plays the role of the rule's $B$ and $Q'$ plays the role of
its $C$. We want $\mathrm{Dep}_\tau(Q'')$, the dependencies of the lone succedent
occurrence. The Axiom clause gives us the two ingredients directly:
$\mathrm{Dep}_{\tau_1}(P'') = \{P'\}$ and $\mathrm{Dep}_{\tau_2}(Q'') = \{Q'\}$. Since
$Q'' \in \Delta_2$, the $\limp$-left clause says
\[
\mathrm{Dep}_\tau(Q'') = \mathrm{Dep}_{\tau_2}(Q'')[\{Q'\} \mapsto \{P'' \limp Q'\}
\cup \mathrm{Dep}_{\tau_1}(P'')]
= \{Q'\}\bigl[\{Q'\} \mapsto \{P'' \limp Q', \, P'\}\bigr].
\]
Definition~3.3's first case applies, since $Q' \in \{Q'\}$: the occurrence $Q'$ is
swapped out completely, leaving
$\mathrm{Dep}_\tau(Q'') = \{P'' \limp Q', \, P'\}$.
In words: the conclusion $Q$ depends on the implication $P \limp Q$ and on the
hypothesis $P$, and on nothing else --- exactly the two ingredients modus ponens
actually consumes. It is also a clean instance of Definition~3.3 firing rather than
sitting idle, in contrast to the no-op case illustrated above: the dependency on $Q'$
does not survive the step unchanged, it is replaced outright.

The $\limp$-right rule is the rule on which the FILL condition will be imposed, and it
is worth noting now, before that condition is even stated, what the dependency clause
for $\limp$-right says on its own terms, with no FILL restriction yet in force.
Discharging $B$ to form $B \limp C$ simply removes $B$ from any dependency set that
mentioned it --- for any other succedent formula $A$, and also for $C$ itself. If $C$
depended on $B$, that dependency is dropped from $B \limp C$'s own dependency set, not
replaced by anything; if $C$ did not depend on $B$, nothing changes. This matches the
discussion in Section~2.1: dependency tracking for $\limp$-right is ``demand-driven'',
recording what was actually used, and forming the implication does not retroactively
manufacture a dependency on $B$ that was not already there.

\subsection{The FILL condition}

We can finally state the condition that picks out FILL among CLL proofs.

\textbf{Definition 3.5.} A proof in FILL is a proof in CLL such that, whenever the rule
$\limp$-right is applied to a proof $\tau$ of $\Gamma, B \vdash C, \Delta$ to obtain
$\Gamma \vdash B \limp C, \Delta$, none of the formula occurrences in $\Delta$ depends
on the occurrence of $B$ in $\tau$ --- that is, $B \notin \mathrm{Dep}_\tau(A)$ for every
$A \in \Delta$.

This condition sits strictly between the implication-right rule of Intuitionistic
Linear Logic, which simply forbids $\Delta$ from being non-empty, and the
implication-right rule of Classical Linear Logic, which places no restriction on
$\Delta$ whatsoever. FILL allows $\Delta$ to be non-empty, but only when none of it was
actually produced using $B$ --- exactly the situation illustrated by the failure of
$\vdash \lneg{A} \parr A$ in Section~2.1, and exactly what is absent in the success case
$A \limp B \vdash \lneg{(A \tensor \lneg{B})}$ of Section~2.2, where the succedent is
always a single formula and the condition is therefore satisfied vacuously at every
$\limp$-right step.

It is worth recording explicitly, as we did informally in Section~2, that some CLL
rules manufacture what we might call \emph{false} dependencies --- antecedent
occurrences that end up with no succedent occurrence depending on them at all. The
rules $I$-left, $\bot$-left, and (for the exponentials) weakening-left are all of this
kind: they introduce a formula on the left that contributes nothing to the proof of
anything on the right. This is why a derivation such as
\begin{center}
\begin{prooftree}
\AxiomC{$A \vdash A$}
\RightLabel{\scriptsize $IL$}
\UnaryInfC{$A, I \vdash A$}
\RightLabel{\scriptsize $\limp R$}
\UnaryInfC{$A \vdash I \limp A$}
\end{prooftree}
\end{center}
is FILL-valid: the implication-right step discharges $I$, and indeed $A$ does not
depend on $I$ --- there was never anything for $A$ to depend on, since $I$ carries no
information. Setting such rules aside, every antecedent occurrence that is actually
used in a CLL proof has at least one succedent occurrence depending on it; this is part
of why, in Section~2.3, the $\parr$-left rule's manufactured dependencies were a
problem worth worrying about, rather than a harmless curiosity.

\subsection{A remark on the intended reading}

It is worth recording, before moving to cut-elimination, the informal reading of
Definition~3.5 that motivates it, extending the usual Brouwer--Heyting--Kolmogorov
explanation of intuitionistic implication. Read a proof of $\Gamma \vdash \Delta$ as a
function taking a proof of every formula in $\Gamma$ to a proof of \emph{some} formula
in $\Delta$, together with a record of which one. A proof of $B \limp C$, on this
reading, ought to be a function taking a proof of $B$ to a proof of $C$ --- nothing
more exotic than the usual intuitionistic reading of implication. Now suppose we have a
proof $\tau$ of $\Gamma, B \vdash C, \Delta$, together with proofs of every formula in
$\Gamma$. This gives us a function taking a proof of $B$ to a proof of \emph{either}
$C$ or some formula in $\Delta$. The FILL condition --- that nothing in $\Delta$
depends on $B$ --- lets us upgrade this to the sharper statement we actually want:
either the function produces a proof of $C$ for every proof of $B$, or it produces a
proof of some fixed formula in $\Delta$ regardless of what proof of $B$ it is given.
Either way, we get a single function out of the proofs of $\Gamma$ landing in
$B \limp C$ or in $\Delta$, which is exactly what a proof of $\Gamma \vdash B \limp C,
\Delta$ should be. Without the FILL condition, this upgrade is not available, and the
reading of $\limp$ as a genuine function type breaks down --- which is the substance of
the failure examined in Section~2.1.

This concludes the formal definition of FILL. We turn next to showing that it
satisfies cut-elimination.

\section{Cut-elimination}

We can now make good on the promise at the end of Section~3: every proof in CLL
reduces to a cut-free proof of the same end-sequent, and the reduction never turns a
FILL proof into something Definition~3.5 rejects --- indeed it can only ever shrink
$\mathrm{Dep}_\tau$, never grow it. We state this precisely as Theorem~4.5 once the
pieces needed to prove it are in place. What follows is an attempt to make the
argument --- which is, in its original form, an exhaustive case analysis running to
several pages~\cite{BraunerDePaiva1996,BraunerDePaiva1997} --- as short and as
motivated as it honestly can be made, while still proving everything that genuinely
needs proving.

\subsection{The shape of the argument}

Every cut-elimination proof, whatever the logic, has the same skeleton, and it is
worth stating it once in plain terms before any bookkeeping starts. Take a cut, and
look at the last rule used on each side to produce the cut formula. Either both sides
just \emph{introduced} it --- the cut formula is the principal formula of the last
rule on both premises --- in which case the cut can be replaced outright by one or two
smaller cuts on its immediate ingredients; call this a \emph{key case}. Or at least one
side's last rule did something else, with the cut formula merely sitting unchanged in
its context; then we slide the cut upward, past that rule, into whichever premise
actually produced the formula, and try again; call this a \emph{permutation}. Repeating
this --- always working on a cut of maximal complexity, and always shrinking either
that complexity or the size of the proof above it --- must terminate in a proof with no
cuts left. That is the entire idea, and it is exactly Gentzen's.

What is specific to FILL is that $\mathrm{Dep}_\tau$ rides along throughout, and we need
every individual rewriting step to leave it no larger than before, so that an $\limp R$
step anywhere else in the proof, relying on some formula \emph{not} depending on the
one just discharged, never finds that fact revoked by a rewrite happening somewhere
else in the tree. Once that is checked step by step, FILL survives the whole procedure
automatically.

Almost every step is exactly as routine as it sounds: run down Definition~3.4's table
and confirm nothing surprising happens. We will not reproduce that check rule by rule
here --- it is the kind of verification that does not reward close reading, and it is
recorded in full in~\cite{BraunerDePaiva1996,BraunerDePaiva1997}. Three things are not
routine, and they are the ones worth understanding properly. The first is the
permutation step for $\parr$-left specifically, not because it is hard but because it
is exactly the step that broke in 1993; seeing it go through correctly is the payoff of
all of Section~3. The second is the key case for $\limp$, the one point in the whole
proof where the FILL side-condition is actually used, rather than merely preserved.
The third is not about FILL at all: cutting against a formula that is about to be
duplicated by contraction does not shrink anything by the usual measure, and needs a
secondary argument before the main induction can proceed. We take each in turn.

\subsection{Two facts we will keep using}

Two structural facts about $\mathrm{Dep}_\tau$ are used, mostly silently, throughout
what follows.

The first is that dependency only ever changes where Definition~3.4 says it does. If a
proof's last rule introduces or discharges neither a given antecedent occurrence $B$
nor a given succedent occurrence $A$ --- both are simply inherited unchanged from an
immediate subproof $\pi$ --- then $A$ depends on $B$ in the bigger proof exactly when
it already did in $\pi$. This is immediate from the table: every clause that does not
mention $B$ leaves any dependency on it untouched, by Definition~3.3's all-or-nothing
behaviour.

The second is the fact that actually licenses doing an induction at all.

\smallskip
\noindent\textbf{Lemma 4.1 (Monotonicity).} Suppose $\tau$ is obtained from proofs
$\pi_1, \ldots, \pi_n$ ($n \le 2$) by one application of a rule $r$. If each $\pi_i$ is
replaced by a proof $\pi_i'$ of the same end-sequent with fewer dependencies, and
$\tau'$ is built from the $\pi_i'$ by the same rule $r$, then $\tau'$ has fewer
dependencies than $\tau$; and if $\tau$ is a FILL proof, then $\tau'$ is too, provided
each $\pi_i'$ is.

\textit{Proof.} Every clause of Definition~3.4 builds $\mathrm{Dep}_\tau(A)$ out of the
$\mathrm{Dep}_{\pi_i}$'s by taking unions of them and substituting one into another via
Definition~3.3; replacing each $\mathrm{Dep}_{\pi_i}$ by a subset of itself can only
shrink whatever is assembled from them this way. The FILL claim follows because
Definition~3.5's condition is checked separately at each $\limp R$ instance, and the
$\limp R$ instances of $\tau'$ are exactly those of the $\pi_i'$, together possibly
with $r$ itself --- each inherited unchanged, or only easier to satisfy once
dependencies have shrunk. $\blacksquare$

This is what lets the argument below proceed by induction at all: at every stage we
replace some subproof by a strictly better one, and Lemma~4.1 is what guarantees the
improvement survives being embedded back into the whole proof, all the way out to the
end-sequent we actually care about.

\subsection{Sliding a cut past an unrelated rule}

Here is the permutation step, stated once for an arbitrary rule $r$ not introducing the
cut formula. Suppose $\pi$ proves $\Gamma \vdash A, \Delta$, and $r$ produces
$\Gamma_2, A \vdash \Delta_2$ from a premise $\pi'$ of $\Gamma_1, A \vdash \Delta_1$
(possibly together with a second premise, left implicit, untouched by what follows).
Cutting $\pi$ against the conclusion of $r$ gives one proof of the end-sequent
$\Gamma_2, \Gamma \vdash \Delta_2, \Delta$; cutting $\pi$ directly against $r$'s premise,
and only then applying $r$, gives another proof of the same end-sequent:

\begin{center}
\begin{prooftree}
\AxiomC{$\pi$}
\noLine
\UnaryInfC{$\Gamma \vdash A, \Delta$}
\AxiomC{$\pi'$}
\noLine
\UnaryInfC{$\Gamma_1, A \vdash \Delta_1$}
\RightLabel{\scriptsize $r$}
\UnaryInfC{$\Gamma_2, A \vdash \Delta_2$}
\RightLabel{\scriptsize $Cut$}
\BinaryInfC{$\Gamma_2, \Gamma \vdash \Delta_2, \Delta$}
\end{prooftree}
\hspace{1.5em}$\rightsquigarrow$\hspace{1.5em}
\begin{prooftree}
\AxiomC{$\pi$}
\noLine
\UnaryInfC{$\Gamma \vdash A, \Delta$}
\AxiomC{$\pi'$}
\noLine
\UnaryInfC{$\Gamma_1, A \vdash \Delta_1$}
\RightLabel{\scriptsize $Cut$}
\BinaryInfC{$\Gamma_1, \Gamma \vdash \Delta_1, \Delta$}
\RightLabel{\scriptsize $r$}
\UnaryInfC{$\Gamma_2, \Gamma \vdash \Delta_2, \Delta$}
\end{prooftree}
\end{center}

\noindent Call the left-hand proof $\tau$ and the right-hand one $\tau'$. (If $r$ is
${!}R$ or $?L$, both of which insist that every context formula already carries a $!$
or a $?$, the rearrangement additionally needs every formula of $\Gamma$ to have a $!$
at the top and every formula of $\Delta$ to have a $?$ at the top, so that the lower cut
on the right still lands somewhere $r$ is entitled to fire on. This is exactly the
situation Section~4.5 below has to engineer.)

\smallskip
\noindent\textbf{Lemma 4.2 (Commutation).} $\tau$ and $\tau'$ have exactly the same
dependencies, and $\tau'$ is a FILL proof whenever $\tau$ is.

This is precisely the situation from Section~2.3, with $r = \parr L$, and it is worth
checking the claim directly against that example rather than against an abstract
table, since the whole point of Definition~3.4 was to make that disagreement disappear.
Take $X = P$, the bystander formula the 1993 term-assignment account wrongly tied to
$A$ in one of the two orderings. In $\tau$ (the order with $\parr L$ first), $P$'s
dependencies are computed via the Cut clause applied to the $\parr L$-derived proof;
since $P$ sits in the part of the succedent inherited from $\Gamma_1 \vdash A, \Delta_1$
untouched by $\parr L$, the Cut clause gives $\mathrm{Dep}_\tau(P) =
\mathrm{Dep}_{\pi_1}(P)$ outright, no substitution ever triggered, because the formula
$\parr L$ is combining does not occur anywhere inside $\pi_1$ to begin with. In $\tau'$
(cut first, $\parr L$ second), the identical computation runs in the other order and
reaches the same set, for the same reason. The two orders agree, where the 1993
account disagreed, precisely because $\mathrm{Dep}_\tau$ reads a formula's dependencies
off the proof that actually produced it, never off whatever happens to sit beside it in
a later sequent.

The general principle behind Lemma~4.2 is exactly this: every clause of
Definition~3.4 substitutes for one specific formula, and never for any other, so
performing a cut (which substitutes for the cut formula) and performing $r$ (which
substitutes for whatever $r$ introduces) in either order reaches the same answer,
because two substitutions keyed to two different formulas simply do not interfere with
one another. The only two rules where this takes a moment longer to see, because both
already perform an internal substitution of their own, are Cut itself and $\limp L$;
both check out by the same principle, applied twice. We omit the remaining cases,
which are routine and recorded in full in~\cite{BraunerDePaiva1996}.

\subsection{Degree, and the cases where the cut simply disappears}

Define the \emph{degree} of a formula by $\partial(A) = 1$ for atomic $A$,
$\partial(A \tensor B) = \partial(A \parr B) = \partial(A \limp B) =
\max\{\partial(A), \partial(B)\} + 1$, and $\partial({!}A) = \partial(?A) =
\partial(A) + 1$. The degree of a cut is the degree of the formula cut, and the degree
of a proof is the largest degree among its cuts.

When both premises of a cut end in a rule introducing the cut formula as principal, the
cut can be eliminated outright, replaced by cuts on strictly smaller formulas. For
$\tensor, I, \parr, \bot$ this is exactly as ordinary as it looks --- cutting
$A \tensor B$ against its own introduction on both sides becomes two cuts, one on $A$
and one on $B$, and so on --- and none of the four needs any hypothesis about FILL at
all: dependencies shrink, and degree strictly drops, for an entirely arbitrary CLL
proof, because none of $\tensor, I, \parr, \bot$ is ever subject to a FILL
side-condition in the first place. The case worth doing by hand is $\limp$, the one
connective FILL actually constrains. Suppose $\pi_1$ proves $\Gamma, A \vdash B, \Delta$
and is turned into $\Gamma \vdash A \limp B, \Delta$ by $\limp R$; suppose $\pi_1'$
proves $\Gamma_2 \vdash A, \Delta_2$ and $\pi_2'$ proves $\Gamma_3, B \vdash \Delta_3$,
combined by $\limp L$ into $\Gamma_2, \Gamma_3, A \limp B \vdash \Delta_2, \Delta_3$.
Cutting the two gives $\tau$, replaced by the modus-ponens rewrite $\tau'$:

\begin{center}
\begin{prooftree}
\AxiomC{$\pi_1$}
\noLine
\UnaryInfC{$\Gamma, A \vdash B, \Delta$}
\RightLabel{\scriptsize $\limp R$}
\UnaryInfC{$\Gamma \vdash A \limp B, \Delta$}
\AxiomC{$\pi_1'$}
\noLine
\UnaryInfC{$\Gamma_2 \vdash A, \Delta_2$}
\AxiomC{$\pi_2'$}
\noLine
\UnaryInfC{$\Gamma_3, B \vdash \Delta_3$}
\RightLabel{\scriptsize $\limp L$}
\BinaryInfC{$\Gamma_2, \Gamma_3, A \limp B \vdash \Delta_2, \Delta_3$}
\RightLabel{\scriptsize $Cut$}
\BinaryInfC{$\Gamma_2, \Gamma_3, \Gamma \vdash \Delta_2, \Delta_3, \Delta$}
\end{prooftree}
\hspace{1em}$\rightsquigarrow$\hspace{1em}
\begin{prooftree}
\AxiomC{$\pi_1'$}
\noLine
\UnaryInfC{$\Gamma_2 \vdash A, \Delta_2$}
\AxiomC{$\pi_1$}
\noLine
\UnaryInfC{$\Gamma, A \vdash B, \Delta$}
\RightLabel{\scriptsize $Cut$}
\BinaryInfC{$\Gamma_2, \Gamma \vdash \Delta_2, B, \Delta$}
\AxiomC{$\pi_2'$}
\noLine
\UnaryInfC{$\Gamma_3, B \vdash \Delta_3$}
\RightLabel{\scriptsize $Cut$}
\BinaryInfC{$\Gamma_3, \Gamma_2, \Gamma \vdash \Delta_3, \Delta_2, \Delta$}
\end{prooftree}
\end{center}

\smallskip
\noindent\textbf{Lemma 4.3 (The implication key case).} If $\tau$ is a FILL proof,
$\tau'$ has fewer dependencies than $\tau$, and $\tau'$ is a FILL proof.

\textit{Proof.} Three groups of succedent occurrences need checking: those from
$\Delta_2$, those from $\Delta$, and those from $\Delta_3$.

An occurrence $X \in \Delta_2$ never has anything to do with $A \limp B$ on either side
of the rewrite, so $\mathrm{Dep}_\tau(X)$ and $\mathrm{Dep}_{\tau'}(X)$ both reduce, via
the Cut clause, straight to $\mathrm{Dep}_{\pi_1'}(X)$, with nothing to compare.

The group $\Delta$ is where the FILL hypothesis is actually spent, and it is the heart
of the whole proof. For $X \in \Delta$, the $\limp R$ clause discharges $A$ outright:
$\mathrm{Dep}_\tau(X) = \mathrm{Dep}_{\pi_1}(X)[\{A\} \mapsto \emptyset]$ --- whatever
$X$ depended on $A$ for, if anything, is simply dropped, not replaced by anything. In
$\tau'$ the corresponding computation instead routes through an ordinary cut on $A$:
$\mathrm{Dep}_{\tau'}(X) = \mathrm{Dep}_{\pi_1}(X)[\{A\} \mapsto
\mathrm{Dep}_{\pi_1'}(A)]$ --- whatever $X$ depended on $A$ for is replaced by whatever
$A$ itself depended on, not dropped. These two recipes agree only because $\tau$ is
FILL: that hypothesis is exactly the statement that no $X \in \Delta$ has
$A \in \mathrm{Dep}_{\pi_1}(X)$ in the first place (Definition~3.5, applied to this very
$\limp R$ step), so both substitutions are vacuous and $\mathrm{Dep}_\tau(X) =
\mathrm{Dep}_{\pi_1}(X) = \mathrm{Dep}_{\tau'}(X)$. Without that hypothesis ---
for an arbitrary CLL proof not assumed to be FILL --- the two recipes can disagree, and
$\tau'$ can come out with a \emph{larger} dependency set than $\tau$, picking up
everything $A$ depended on by a route that discharging $A$ was supposed to have closed
off. This is the one point in the entire proof where FILL is not merely preserved but
genuinely used: the side-condition that legitimised the original $\limp R$ step is
precisely what keeps eliminating the cut on that same implication safe.

The group $\Delta_3$ is routine bookkeeping by comparison. Both
$\mathrm{Dep}_\tau(X)$ and $\mathrm{Dep}_{\tau'}(X)$ reduce, when
$B \in \mathrm{Dep}_{\pi_2'}(X)$, to
$(\mathrm{Dep}_{\pi_2'}(X) - \{B\}) \cup \mathrm{Dep}_{\pi_1'}(A) \cup
\mathrm{Dep}_{\pi_1}(B)[\{A\} \mapsto \emptyset]$, and to $\mathrm{Dep}_{\pi_2'}(X)$
unchanged otherwise; the only point needing care is that $A$ cannot itself occur among
$\pi_2'$'s formula occurrences, so the two substitutions involved --- one keyed to $A$,
one to $B$ --- cannot interfere, whichever order they are performed in.

FILL-validity of $\tau'$ follows because every $\limp R$ instance surviving into
$\tau'$ is inherited unmodified from $\pi_1, \pi_1', \pi_2'$; the only $\limp R$
instance that disappears is the very one just eliminated, and there is nothing left to
check for an instance no longer present. $\blacksquare$

The non-implication key cases are recorded in full in~\cite{BraunerDePaiva1996}; none
needs anything beyond the routine check already illustrated for $\parr L$ in the
previous subsection.

\subsection{The one genuine wrinkle: duplicating a $!$-formula}

Suppose the cut formula is ${!}A$, produced on one side by ${!}R$ (promotion) and
consumed, on the other, not by ${!}L$ but by contraction $CL$, merging two earlier
occurrences ${!}A', {!}A''$ into one. Naively applying the key-case recipe --- replace
the cut on ${!}A$ by a cut on the smaller formula $A$ --- runs into a genuine
obstruction: contraction does not reduce a formula's complexity at all, so the naive
rewrite leaves us with \emph{two} copies of the promotion, cut against the same two
original occurrences, at exactly the degree we started with. The dependency
computation still behaves (nothing grows), but the rewrite makes no progress: it only
relocates the difficulty one step further up the proof.

The fix is to stop treating this as a key case and instead chase the antecedent
occurrence of ${!}A$ \emph{upward}, through however many further contractions separate
it from wherever it was actually produced. Following it up through a proof, exactly one
of three things eventually happens: it was introduced by ${!}L$ (dereliction, turning
an ordinary $A$ into ${!}A$), it was introduced by weakening $WL$ (manufactured out of
nothing), or the track runs all the way back to an axiom. Wherever it ends, the proof
can be restructured so that the promotion on the other side is duplicated --- once for
each branch the intervening contractions split into --- and cut in \emph{directly}
against that endpoint, rather than against the foot of the contraction chain. Once
relocated that far, the cut either vanishes outright (axiom), reduces to a cut on the
strictly smaller formula $A$ (${!}L$), or vanishes because weakening discards its
formula regardless of what is cut against it ($WL$); only then does the degree
genuinely drop.

\smallskip
\noindent\textbf{Lemma 4.4 (The exponential pseudo-key-cases).} If a cut on ${!}A$
meets a $CL$ on the other side (dually, ${?}A$ meeting $CR$), there is a proof of the
same end-sequent, of strictly smaller degree, with fewer dependencies, which is FILL
whenever the original proof is.

This is the only part of the construction needing a second induction measure, since
relocating the cut past one contraction does not itself shrink degree: the relocation
is justified separately, by induction on the height of the side of the proof being
chased upward, and only once it reaches an endpoint does the main, degree-based
induction resume. We do not reproduce that secondary induction here --- it runs to
several pages of case-splitting with no further surprises once the idea above is clear,
and the complete argument is Lemma~3.10 of~\cite{BraunerDePaiva1996}. What is worth
recording is \emph{why} dependencies and FILL survive it regardless: every step of the
relocation copies the promotion proof verbatim against a strictly shorter proof, and
copying a step verbatim cannot manufacture a dependency that was not already implicit
in performing that same step twice. The dual situation, ${?}L$ meeting $CR$, is handled
by the identical argument with left and right exchanged.

\subsection{Putting the pieces together}

The procedure is now exactly what Section~4.1 promised: find a cut of maximal degree;
if both premises end in a rule introducing the cut formula, apply the relevant key case
(Section~4.4, invoking Lemma~4.4 first if a contraction is in the way); otherwise slide
the cut upward past whichever premise's last rule did not introduce it, by Lemma~4.2,
and try again. This strictly decreases either the degree of the proof or, within a
fixed degree, the combined height of the proofs above the cut, so it terminates;
iterating over degree, from the largest down, removes every cut.

\smallskip
\noindent\textbf{Theorem 4.5 (Cut-Elimination for FILL).} Given a proof $\tau$ of
$\Gamma \vdash \Delta$, there is a cut-free proof $\tau'$ of $\Gamma \vdash \Delta$ such
that, if $\tau$ is a FILL proof, $\tau'$ is too, and the end-sequent of $\tau'$ has
fewer dependencies than the end-sequent of $\tau$.

\textit{Proof.} Immediate from Lemma~4.1 together with Lemmas~4.2--4.4, iterated until
no cuts remain: each individual rewriting step has already been shown to leave
dependencies no larger and FILL-validity intact, and Lemma~4.1 is exactly what lets
these local guarantees survive being re-embedded in the whole proof at every stage.
$\blacksquare$

One qualification is worth restating plainly, since it is easy to read past it: the
\emph{fewer dependencies} half of the theorem genuinely needs the FILL hypothesis, not
just the FILL conclusion. Every key case except $\limp$ shrinks dependencies for an
arbitrary CLL proof, FILL or not; $\limp$'s key case (Lemma~4.3) only does so because
the $\limp R$ step about to be eliminated was already FILL-legal. So the one place
dependency genuinely earns its keep --- guaranteeing that cut-elimination cannot
accidentally invalidate a discharge elsewhere in the proof --- is exactly the place the
side-condition itself lives. That is not a coincidence: it is the reason
Definition~3.5 was stated the way it was.

\section{Related work and conclusions}

\subsection{This work's continuation, and the history of connections in proofs}

The present paper is a journal version of~\cite{BraunerDePaiva1997}. This line
of work was also continued in a modal-logical setting in the paper~\cite{Brauner2000}, which
introduced a new sequent system for the modal logic S5. The new formulation
of S5 involves the notion of a connection between formula occurrences in a proof,
which can be seen as a way to keep track of dependencies in a proof (that is,
another notion of dependencies, a notion appropriate for the modal logic S5).
In that paper connections are used to impose a restriction on the introduction
rules for the modal operators, similar to the way in which dependencies
in the present paper are used to impose a restriction on the implication right
rule. The history of the notion of a connection in a proof goes back at least as
long as to~\cite{Prawitz1965}, where it is used to give a natural deduction formulation of S5.
Along different lines, it is relevant to mention what are called flow-graphs in the
paper~\cite{Carbone1997}, where a notion of connection is used to analyse cut-elimination and
the Craig Interpolation Theorem for classical propositional logic.

\subsection{Other approaches to cut-elimination for FILL}

The difficulty with FILL's sequent calculus --- that a naive formulation breaks
cut-elimination --- was noticed by several people, and the resulting papers
take quite different routes to a repair.

\paragraph{Bellin's repair via proof nets.} Bellin~\cite{Bellin1997} replaces
unconditional let-binding in par-left with conditional let-binding: the
pattern variable is only bound into a branch's term if it actually appears
free there. Cut-elimination for this repair was established by reduction to
the already-available cut-elimination for proof-nets for MLL with the Mix
rule, rather than by a direct argument inside the repaired sequent calculus
itself. This is effective, but the detour means the result is about a
strictly larger system (MLL plus Mix), and gives no direct handle on how
dependency behaves rule by rule in the sequent calculus. Section~4 above is,
in part, an attempt to give that direct account.

\paragraph{Bierman.} Bierman~\cite{Bierman1996} located the fault in the
original 1993 system precisely: the problem is in par-left's unconditional
binding of a pattern variable into every term in both output contexts,
making the side-condition on implication-right unstable under commutation.
His note does not itself supply a cut-elimination proof; it records the
problem and sketches the fix Bellin had communicated. The worked
counterexample it provides has become a standard benchmark: every subsequent
paper produces a proof of Bierman's example sequent to demonstrate that its
own formulation handles the case correctly. Section~2.3 above gives ours.

In further, independent work, Bierman applied Parigot's $\lambda\mu$
technique directly to CLL~\cite{Bierman1999}, with no reference to FILL: the
resulting linear $\lambda\mu$-calculus was offered as a Curry--Howard
account of classical linear logic on its own terms. With hindsight, the
same move this paper makes at the level of sequents --- a FILL proof is a
CLL proof satisfying an extra condition on implication-right --- can be
made at the level of terms: restricting Bierman's calculus so that the
$\mu$-binder discharged by Passivate never occurs free in any passive
conclusion's term yields a $\lambda$-calculus for FILL, which Bierman did
not himself draw out. The correspondence is partial, though: CLL
cut-elimination and reduction agree exactly down to the
(Promotion, Dereliction)-cut, the exponential pseudo-key-case of
Section~4.5, where it breaks down. One structural point is worth flagging:
$\parr$ in CLL is derived rather than primitive in~\cite{Bierman1999}, defined
as $(A^\perp \otimes B^\perp)^\perp$, so its harmony is inherited from
$\otimes$ and negation rather than established independently --- a
different resolution of the difficulty motivating our own approach.

\paragraph{Cockett and Seely.} Cockett and Seely~\cite{Cockett1997}
replace the proof-theoretic question entirely with a graphical one, asking
whether circuits --- a typed extension of Girard--Danos--Regnier proof nets
over linearly distributive categories --- reduce to a unique normal form.
They are explicit that ordinary cut-elimination fails for FILL's sequent
calculus and that circuit-confluence is a distinct notion of proof identity,
not equivalent to it. This sidesteps rather than answers the original
question: a circuit-identity result is not a cut-elimination theorem for the
system Hyland and de Paiva's semantics was meant to match.

\paragraph{De Paiva and Ritter: FILL$\mu$.} De Paiva and
Ritter~\cite{DePaivaRitter2006} give the Curry--Howard term assignment for
FILL, building on Pym and Ritter's $\lambda\mu\nu$-calculus. The resulting
calculus, FILL$\mu$, has typing judgements of the form
$\Gamma \vdash M : A^\sigma, \alpha_1 : A_1^{\sigma_1}, \dots$, where the
$\sigma_i$ are decorations tracking which variables a named passive
conclusion depends on; the FILL side-condition on implication-right becomes
$x \notin NF(\Delta)$. This is Definition~3.5 incarnated as a typing
condition --- the decorations are precisely $\mathrm{Dep}_\tau$ encoded at
the term level. Subject reduction, strong normalisation, confluence, and a
full correspondence with FILL sequent derivations are all established. A
categorical soundness result is also given: weakly distributive categories
with a right adjoint to tensor but without negation are sound for
FILL$\mu$, extending the semantics of the original sequent calculus~\cite{Hyland1993}
to the term calculus, via the same notion of independence --- a morphism
$f : A \otimes B \to C \parr D$ has $C$ independent of $B$ exactly when $f$
factors through a weak distributivity map separating $C$ from $B$. The
relationship between FILL$\mu$ and Bierman's classical linear
$\lambda$-calculus is left as an open conjecture.

\paragraph{Clouston, Dawson, Gor\'e and Tiu.}
Clouston et al.~\cite{Clouston2013} extend FILL to Bi-Intuitionistic Linear
Logic (BiILL) by adding a co-implication connective, left adjoint to par.
BiILL admits a Belnap display calculus inheriting cut-admissibility for
free, and a nested deep-inference presentation of FILL itself can be
extracted, with terminating proof search. The cost is that completeness of
the FILL fragment is never established by staying inside FILL --- it is
obtained via BiILL's Belnap-completeness for the larger system, then a
separation theorem back down. The approach also does not extend
straightforwardly to FILL with additives, as the authors remark.

\paragraph{Eades and de Paiva.} A direct, syntactic cut-elimination proof
for Bellin's repaired calculus --- with no detour through proof nets --- was
given by Eades and de Paiva~\cite{Eades2016,Eades2020}, a full
case analysis inside the term-annotated sequent calculus. The Agda
development accompanying their paper covers the categorical semantics
($\mathbf{Dial}_2(\mathbf{Sets})$ as an LNL model of FILL) rather than the
cut-elimination proof itself, which remains a hand argument with details
deferred to a companion technical report. A conjecture
in~\cite{Eades2016,Eades2020}, not proved there, is that their
cut-elimination result could be derived as a corollary of the one in this
paper by erasing terms; that conjecture remains open.

We do not conclude that any one of these six approaches is best, since they
answer to different demands. The dependency-relation account given here
satisfies the standard we set out to meet: a cut-elimination proof that
traditional proof-theorists --- no category theory, no proof-nets required
--- can follow line by line, with the case analysis exhaustive and
machine-checkable in principle. What it does not give is a Curry--Howard
term assignment with its own route to categorical semantics, the way
FILL$\mu$'s decorations might do, eventually. FILL$\mu$ provides the terms
--- Curry--Howard is genuinely delivered --- but the categorical semantics
is exactly where it currently falls short: soundness is known for full
linear categories without negation, but no model has been shown to capture
FILL$\mu$'s notion of dependency intrinsically, the way $\mathrm{Dep}_\tau$
does for this paper's sequent calculus. Cockett and Seely's circuits answer
a different question again: confluence of circuit reduction is a coherence
theorem for a graphical calculus that is neither sequent calculus nor
natural deduction. Bellin's proof-net repair is, by the lights of those who
work comfortably with proof-nets, a genuine demonstration that FILL
satisfies cut-elimination --- but only when the logic satisfies the Mix
rule, a dubious addition to Linear Logic. Eades and de Paiva's proof is
built on Bellin's proof-net result rather than reconstructed by direct case
analysis, and is not machine-checked as we had hoped.

\subsection{The Anderson--Belnap precedent}

The dependency-tracking device central to this paper is not new to linear
logic. As noted in the introduction, Anderson and Belnap's Fitch-style
natural deduction for the relevance logics R, E, and T~\cite{AndersonBelnap1975}
annotates every proof line with the set of hypothesis-numbers it depends on,
and restricts conditionalization to require that the discharged hypothesis's
number appear in that set. This is structurally the same condition as
Definition~3.5, motivated by relevance rather than by constructivity in the
presence of multiple conclusions, and arriving independently two decades
earlier.

What is worth being precise about is what this precedent does and does not
establish. It shows that tracking genuine dependency to license a discharge
is an idea with a track record, in a setting entirely independent of
linearity. It does not show that the idea is, on its own, theoretically
complete in the sense of Prawitz or Dummett: Anderson and Belnap's
bookkeeping is bolted onto rules whose harmony was never independently
established, and no geometry of proofs (coherence theorem, normalization via
introduction/elimination inversion) has come from this lineage in the
sixty-plus years since. We make no such claim for the relation defined here
either. What we take from the comparison is narrower: that recurring,
independently motivated occurrences of the same device across unrelated
logics are evidence that it is tracking something real, not that it is, by
itself, sufficient for all purposes one might want it to serve.

\subsection{Open questions}

Several things this paper does not address seem worth naming explicitly,
both to be honest about what is proved here and because some of them look
tractable.

\paragraph{The Eades--de Paiva conjecture.} As noted above, Eades and de
Paiva conjecture that their cut-elimination result (for Bellin's
term-annotated calculus) can be derived as a corollary of the
dependency-relation result by erasing terms. Making this precise requires
specifying the relationship between free-variable information in terms and
the dependency relation more carefully than either paper does. Working this
out could clarify exactly what, if anything, the term assignment adds over
the dependency relation for the purposes of the cut-elimination argument.

\paragraph{Harmony.} Sections~4.4--4.5 show that $\mathrm{Dep}_\tau$ shrinks
at every cut-elimination step. What is not shown is that the rules as a
whole satisfy any harmony condition in the sense of Prawitz: that each
elimination rule gives back exactly what its introduction rule licenses, no
more and no less. This is a meaningful question for par in particular, given
that par's rule is precisely what caused the original failure. We have not
attempted to answer it here.

\paragraph{Geometry of FILL proofs.} The dependency-relation approach
yields a cut-elimination theorem and a FILL-valid calculus, but no notion of
proof identity beyond definitional equality of derivations. Cockett and
Seely's circuit calculus provides one notion of proof identity for a related
system (commutative, no additives), but the relationship between their
circuits and dependency-relation derivations, and whether the dependency
relation can be made to support a coherence theorem of its own, is not clear to us.

\paragraph{Additives.} The system treated here is the
multiplicative-exponential fragment. Clouston et al.\ exhibit
FILL+additive sequents that are BiILL-valid but not FILL-valid, so any
proof-theoretic extension has to negotiate a genuine conservativity failure, and neither the display-calculus method nor the dependency-relation approach
has been extended to cover this case.

\paragraph{FILL$\mu$ and Bierman's classical linear $\lambda$-calculus.}
De Paiva and Ritter~\cite{DePaivaRitter2006} note that restricting
FILL$\mu$ to classical linear logic --- erasing the dependency
side-condition that FILL$\mu$ inherits from its construction via Pym and
Ritter's $\lambda\mu\nu$-calculus --- should yield a calculus equivalent to
Bierman's classical linear $\lambda$-calculus~\cite{Bierman1999}, though they
state this as a belief to be checked rather than a proof. The two calculi
otherwise arose independently and address complementary halves of the same
difficulty: Bierman's is built directly for CLL and is exercised hardest by
the exponential modalities, where its correspondence with CLL
cut-elimination breaks down; FILL$\mu$ is built to handle multiple
conclusions, the original source of FILL's difficulty, with the
exponentials not its focus. $\mathrm{Dep}_\tau$ is a natural candidate for
relating them independently of this conjecture: if Bierman's $\mu$-labels
and FILL$\mu$'s decorations could be shown to carry the same dependency
information under some translation, that would be term-level confirmation
of exactly the claim this paper makes at the level of sequents, that a FILL
proof is nothing more than a CLL proof obeying the extra condition on
implication-right.

\subsection{Conclusions}

The main result of this paper --- that the dependency-relation formulation
of FILL admits a direct cut-elimination proof, with no enlargement of the
logic, no change of formalism, and no borrowed completeness from a larger
system --- was established in the technical report~\cite{BraunerDePaiva1996} and the
conference version~\cite{BraunerDePaiva1997}. This note is an attempt to give the
argument a more accessible presentation, to fill in the exponential cases
omitted from those versions, and to locate the result in its broader context
now that several other approaches to the same problem exist and can be
compared.

The dependency relation $\mathrm{Dep}_\tau$ introduced in Section~3 is, we
think, worth attention beyond the repair job it was built for. It is a
proof-relevant account of information flow: given any CLL proof, it records
which hypotheses actually contributed to which conclusions, as opposed to
being merely available. This notion is well-defined, compositional, and
computable directly from the structure of the proof. We believe it should be
useful wherever the question of which hypotheses a conclusion genuinely
depends on is relevant --- in resource-sensitive type theories, in program
slicing, in the analysis of multi-conclusion calculi for other substructural
logics. We do not pursue any of these applications here, but mention them as
one reason to think that the main result, while modest in its technical
reach, concerns a definitional idea that earns its keep.

\subsection*{A personal note}

This paper is a contribution to a volume celebrating a milestone in the career
of Luiz Carlos Pereira, a logician whose intellectual honesty and generosity
have been a constant point of reference for us both. One of us (V.~de~P.)
has had the particular privilege of knowing that any question --- however half-formed, however embarrassing to ask --- will be received by Luiz Carlos
with patience and genuine engagement. That kind of trust is rare in any intellectual community, and rarer still in logic. We are both grateful for
his friendship, and hope this small piece of work is a fitting token of it.

\medskip
\noindent\textit{I (T.~B.) first met Luiz Carlos Pereira when we both participated in a 1993 summerschool on proof-theory, taking place in Chambery, France. At that time, I was a computer science and math student, doing a PhD on computational interpretations of intuitionistic linear logic. I enjoyed my conversations with Luiz Carlos, which was one of my first encounters with more philosophical aspects of logic. We also met on later occasions, for example the 2017 Brazilian Logic Conference where Luiz Carlos introduced me to ecumenical logic and - hospitable as always - he invited me to a bar specializing in Brazil’s national liquor, cachaça.}

\bibliographystyle{plain}
\bibliography{references}

\appendix

\section{CLL proof-rules, and \texorpdfstring{$\mathrm{Dep}_\tau$}{Dep} for the exponentials}

For completeness, since Definitions 3.2 and 3.4 both need it, here are the full
inference rules of CLL, and the clauses completing Definition~3.4 for the exponential modalities and their structural rules. Both follow the conventions of Section~3
without modification; nothing here is new.

\bigskip
\noindent\textit{The rules of CLL.} (Exchange is omitted, as in the main text; we take
it for granted throughout.)

\begin{framed}
\bigskip

\begin{center}
\begin{minipage}[b]{0.28\textwidth}\centering
\begin{prooftree}
\AxiomC{}
\RightLabel{\scriptsize $Ax$}
\UnaryInfC{$A \vdash A$}
\end{prooftree}
\end{minipage}\hfill
\begin{minipage}[b]{0.65\textwidth}\centering
\begin{prooftree}
\AxiomC{$\Gamma \vdash A, \Delta$}
\AxiomC{$\Gamma_2, A \vdash \Delta_2$}
\RightLabel{\scriptsize $Cut$}
\BinaryInfC{$\Gamma_2, \Gamma \vdash \Delta_2, \Delta$}
\end{prooftree}
\end{minipage}
\end{center}

\medskip

\begin{center}
\begin{minipage}[b]{0.44\textwidth}\centering
\begin{prooftree}
\AxiomC{$\Gamma, A, B \vdash \Delta$}
\RightLabel{\scriptsize $\tensor L$}
\UnaryInfC{$\Gamma, A \tensor B \vdash \Delta$}
\end{prooftree}
\end{minipage}\hfill
\begin{minipage}[b]{0.52\textwidth}\centering
\begin{prooftree}
\AxiomC{$\Gamma \vdash A, \Delta$}
\AxiomC{$\Gamma_2 \vdash B, \Delta_2$}
\RightLabel{\scriptsize $\tensor R$}
\BinaryInfC{$\Gamma, \Gamma_2 \vdash A \tensor B, \Delta, \Delta_2$}
\end{prooftree}
\end{minipage}
\end{center}

\smallskip

\begin{center}
\begin{minipage}[b]{0.44\textwidth}\centering
\begin{prooftree}
\AxiomC{$\Gamma \vdash \Delta$}
\RightLabel{\scriptsize $IL$}
\UnaryInfC{$\Gamma, I \vdash \Delta$}
\end{prooftree}
\end{minipage}\hfill
\begin{minipage}[b]{0.44\textwidth}\centering
\begin{prooftree}
\AxiomC{}
\RightLabel{\scriptsize $IR$}
\UnaryInfC{$\vdash I$}
\end{prooftree}
\end{minipage}
\end{center}

\medskip

\begin{center}
\begin{minipage}[b]{0.52\textwidth}\centering
\begin{prooftree}
\AxiomC{$\Gamma, A \vdash \Delta$}
\AxiomC{$\Gamma_2, B \vdash \Delta_2$}
\RightLabel{\scriptsize $\parr L$}
\BinaryInfC{$\Gamma, \Gamma_2, A \parr B \vdash \Delta, \Delta_2$}
\end{prooftree}
\end{minipage}\hfill
\begin{minipage}[b]{0.44\textwidth}\centering
\begin{prooftree}
\AxiomC{$\Gamma \vdash A, B, \Delta$}
\RightLabel{\scriptsize $\parr R$}
\UnaryInfC{$\Gamma \vdash A \parr B, \Delta$}
\end{prooftree}
\end{minipage}
\end{center}

\smallskip

\begin{center}
\begin{minipage}[b]{0.28\textwidth}\centering
\begin{prooftree}
\AxiomC{}
\RightLabel{\scriptsize $\bot L$}
\UnaryInfC{$\bot \vdash$}
\end{prooftree}
\end{minipage}\hfill
\begin{minipage}[b]{0.44\textwidth}\centering
\begin{prooftree}
\AxiomC{$\Gamma \vdash \Delta$}
\RightLabel{\scriptsize $\bot R$}
\UnaryInfC{$\Gamma \vdash \bot, \Delta$}
\end{prooftree}
\end{minipage}
\end{center}

\medskip

\begin{center}
\begin{minipage}[b]{0.52\textwidth}\centering
\begin{prooftree}
\AxiomC{$\Gamma \vdash A, \Delta$}
\AxiomC{$\Gamma_2, B \vdash \Delta_2$}
\RightLabel{\scriptsize $\limp L$}
\BinaryInfC{$\Gamma, \Gamma_2, A \limp B \vdash \Delta, \Delta_2$}
\end{prooftree}
\end{minipage}\hfill
\begin{minipage}[b]{0.44\textwidth}\centering
\begin{prooftree}
\AxiomC{$\Gamma, A \vdash B, \Delta$}
\RightLabel{\scriptsize $\limp R$}
\UnaryInfC{$\Gamma \vdash A \limp B, \Delta$}
\end{prooftree}
\end{minipage}
\end{center}

\medskip

\begin{center}
\begin{minipage}[b]{0.44\textwidth}\centering
\begin{prooftree}
\AxiomC{$\Gamma, A \vdash \Delta$}
\RightLabel{\scriptsize ${!}L$}
\UnaryInfC{$\Gamma, {!}A \vdash \Delta$}
\end{prooftree}
\end{minipage}\hfill
\begin{minipage}[b]{0.5\textwidth}\centering
\begin{prooftree}
\AxiomC{${!}\Gamma \vdash A, ?\Delta$}
\RightLabel{\scriptsize ${!}R$}
\UnaryInfC{${!}\Gamma \vdash {!}A, ?\Delta$}
\end{prooftree}
\end{minipage}
\end{center}

\smallskip

\begin{center}
\begin{minipage}[b]{0.5\textwidth}\centering
\begin{prooftree}
\AxiomC{${!}\Gamma, A \vdash ?\Delta$}
\RightLabel{\scriptsize $?L$}
\UnaryInfC{${!}\Gamma, ?A \vdash ?\Delta$}
\end{prooftree}
\end{minipage}\hfill
\begin{minipage}[b]{0.44\textwidth}\centering
\begin{prooftree}
\AxiomC{$\Gamma \vdash A, \Delta$}
\RightLabel{\scriptsize $?R$}
\UnaryInfC{$\Gamma \vdash ?A, \Delta$}
\end{prooftree}
\end{minipage}
\end{center}

\medskip

\begin{center}
\begin{minipage}[b]{0.44\textwidth}\centering
\begin{prooftree}
\AxiomC{$\Gamma \vdash \Delta$}
\RightLabel{\scriptsize $WL$}
\UnaryInfC{$\Gamma, {!}A \vdash \Delta$}
\end{prooftree}
\end{minipage}\hfill
\begin{minipage}[b]{0.44\textwidth}\centering
\begin{prooftree}
\AxiomC{$\Gamma \vdash \Delta$}
\RightLabel{\scriptsize $WR$}
\UnaryInfC{$\Gamma \vdash ?A, \Delta$}
\end{prooftree}
\end{minipage}
\end{center}

\smallskip

\begin{center}
\begin{minipage}[b]{0.44\textwidth}\centering
\begin{prooftree}
\AxiomC{$\Gamma, {!}A, {!}A \vdash \Delta$}
\RightLabel{\scriptsize $CL$}
\UnaryInfC{$\Gamma, {!}A \vdash \Delta$}
\end{prooftree}
\end{minipage}\hfill
\begin{minipage}[b]{0.44\textwidth}\centering
\begin{prooftree}
\AxiomC{$\Gamma \vdash ?A, ?A, \Delta$}
\RightLabel{\scriptsize $CR$}
\UnaryInfC{$\Gamma \vdash ?A, \Delta$}
\end{prooftree}
\end{minipage}
\end{center}

\bigskip
\end{framed}

\bigskip
\noindent\textit{$\mathrm{Dep}_\tau(A)$ for the exponentials}, continuing
Definition~3.4 in exactly the same style: genuine dependencies still originate only at
axioms, and every clause below is the same combination of ``inherit unchanged'' and
``update via Definition~3.3'' as the multiplicative table.

\begin{framed}
\bigskip
\noindent\textbf{${!}$-left.}
\begin{center}
\begin{prooftree}
\AxiomC{$\Gamma, B \vdash \Delta$}
\RightLabel{\scriptsize ${!}L$}
\UnaryInfC{$\Gamma, {!}B \vdash \Delta$}
\end{prooftree}
\end{center}
$\mathrm{Dep}_\tau(A) = \mathrm{Dep}_{\tau_1}(A)[\{B\} \mapsto \{{!}B\}]$.

\bigskip
\noindent\textbf{${!}$-right.}
\begin{center}
\begin{prooftree}
\AxiomC{${!}\Gamma \vdash B, ?\Delta$}
\RightLabel{\scriptsize ${!}R$}
\UnaryInfC{${!}\Gamma \vdash {!}B, ?\Delta$}
\end{prooftree}
\end{center}
If $A \in {?}\Delta$: $\mathrm{Dep}_\tau(A) = \mathrm{Dep}_{\tau_1}(A)$.
If $A = {!}B$: $\mathrm{Dep}_\tau(A) = \mathrm{Dep}_{\tau_1}(B)$.

\bigskip
\noindent\textbf{$?$-left.}
\begin{center}
\begin{prooftree}
\AxiomC{${!}\Gamma, B \vdash ?\Delta$}
\RightLabel{\scriptsize $?L$}
\UnaryInfC{${!}\Gamma, ?B \vdash ?\Delta$}
\end{prooftree}
\end{center}
$\mathrm{Dep}_\tau(A) = \mathrm{Dep}_{\tau_1}(A)[\{B\} \mapsto \{?B\}]$.

\bigskip
\noindent\textbf{$?$-right.}
\begin{center}
\begin{prooftree}
\AxiomC{$\Gamma \vdash B, \Delta$}
\RightLabel{\scriptsize $?R$}
\UnaryInfC{$\Gamma \vdash ?B, \Delta$}
\end{prooftree}
\end{center}
If $A \in \Delta$: $\mathrm{Dep}_\tau(A) = \mathrm{Dep}_{\tau_1}(A)$.
If $A = {?}B$: $\mathrm{Dep}_\tau(A) = \mathrm{Dep}_{\tau_1}(B)$.

\bigskip
\noindent\textbf{Weakening-left.}
\begin{center}
\begin{prooftree}
\AxiomC{$\Gamma \vdash \Delta$}
\RightLabel{\scriptsize $WL$}
\UnaryInfC{$\Gamma, {!}B \vdash \Delta$}
\end{prooftree}
\end{center}
$\mathrm{Dep}_\tau(A) = \mathrm{Dep}_{\tau_1}(A)$.

\bigskip
\noindent\textbf{Weakening-right.}
\begin{center}
\begin{prooftree}
\AxiomC{$\Gamma \vdash \Delta$}
\RightLabel{\scriptsize $WR$}
\UnaryInfC{$\Gamma \vdash ?B, \Delta$}
\end{prooftree}
\end{center}
If $A \in \Delta$: $\mathrm{Dep}_\tau(A) = \mathrm{Dep}_{\tau_1}(A)$.
If $A = {?}B$: $\mathrm{Dep}_\tau(A) = \emptyset$.

\bigskip
\noindent\textbf{Contraction-left.}
\begin{center}
\begin{prooftree}
\AxiomC{$\Gamma, {!}B', {!}B'' \vdash \Delta$}
\RightLabel{\scriptsize $CL$}
\UnaryInfC{$\Gamma, {!}B \vdash \Delta$}
\end{prooftree}
\end{center}
$\mathrm{Dep}_\tau(A) = \mathrm{Dep}_{\tau_1}(A)[\{{!}B', {!}B''\} \mapsto \{{!}B\}]$.

\bigskip
\noindent\textbf{Contraction-right.}
\begin{center}
\begin{prooftree}
\AxiomC{$\Gamma \vdash ?B', ?B'', \Delta$}
\RightLabel{\scriptsize $CR$}
\UnaryInfC{$\Gamma \vdash ?B, \Delta$}
\end{prooftree}
\end{center}
If $A \in \Delta$: $\mathrm{Dep}_\tau(A) = \mathrm{Dep}_{\tau_1}(A)$.
If $A = {?}B$: $\mathrm{Dep}_\tau(A) = \mathrm{Dep}_{\tau_1}({?}B') \cup
\mathrm{Dep}_{\tau_1}({?}B'')$.
\end{framed}


\end{document}